\documentclass[twocolumn,preprintnumbers,amsmath,amssymb,floatfix,prd,superscriptaddress]{revtex4}

\usepackage{graphicx}
\usepackage{dcolumn}
\usepackage{bm}
\usepackage{natbib}
\usepackage{xcolor}
\definecolor{RED}{named}{red}
\usepackage{subcaption}
\usepackage{url}
\usepackage{hyperref}
\hypersetup{colorlinks,citecolor=cyan}
\hypersetup{
    colorlinks=true,
    linkcolor=cyan,
    filecolor=cyan,
    urlcolor=cyan,
    }

\newcommand{\rev}[1]{\textcolor{blue}{#1}}

\begin{document}
\nocite{*}

\title{Probing extra dimensions with gravitational time delay, black hole shadows, and accretion disks}

\author{Md Khalid Hossain}
\email{mdkhalid.ac@gmail.com}
\affiliation{Department of Physics, Indian Institute of Technology Hyderabad, Kandi, Sangareddy, Telengana 502285, India}
\author{Aritra Sanyal}
\email{aritrasanyal1@gmail.com}
\author{Anikul Islam}
\email{anikulislam0025@gmail.com}
\author{Farook Rahaman}
\email{rahaman@associates.iucaa.in}
\affiliation{
Department of Mathematics, Jadavpur University,
Kolkata 700032, West Bengal, India
}

\date{\today}

\begin{abstract}
The braneworld paradigm, in which our observable universe is realized as a four-dimensional brane embedded in a five-dimensional Anti-de Sitter ($\mathrm{AdS}_5$) bulk spacetime, provides a compelling extension of general relativity and predicts corrections to the effective gravitational field on the brane. The corresponding black hole solution offers a natural framework for exploring observational signatures of extra-dimensional gravity in the strong-field regime. In this work, we present a unified study of gravitational time delay, the photon sphere, black hole shadow, and optically thin accretion disk images in this geometry. We evaluate the excess gravitational time delay relative to the Schwarzschild spacetime and investigate its dependence on the extra-dimensional parameter and the black hole mass. We further examine how the braneworld corrections modify the photon sphere, shadow morphology, and accretion disk appearance, thereby providing a coherent picture of their impact on strong-gravity observables. Our analysis establishes a comprehensive framework for assessing the observational consequences of extra-dimensional gravity and highlights the potential of future high-resolution astronomical observations to test braneworld scenarios.
\end{abstract}

\maketitle


\section{Introduction}
\label{sec:intro}

The well-known gravitational or Shapiro time delay effect occurs when light propagates in a gravitational field, adding an additional delay to the time needed for light transmission between two places in Euclidean space~\cite{Shapiro1964,Shapiro1968}. One of the traditional tests of general relativity is the observation of the time delay effect in the solar system~\cite{Will2014}. The Principle of Equivalence~\cite{Nordtvedt1968} and the dark sector of the universe~\cite{Bertone2005,Copeland2006} have also been investigated using the difference in gravitational time delay between photons or gravitational waves and neutrinos or any other neutral particle with non-zero mass. These days, pulsar masses in binary systems are frequently determined using the gravitational time delay effect~\cite{Kramer2006,Wex2014}. The standard method for estimating gravitational time delay is to compare the additional coordinate time required by a photon or particle traveling round-trip in a large object's gravitational field to the coordinate time needed when the gravitating object is not there. Nevertheless, in a gravitational environment, the coordinate time difference cannot be measured; instead, it must be converted into the proper time difference, which may be measured. If the observer is positioned at a stronger gravitational field than the gravitational field the photon encountered during its journey, the so-called gravitational time advancement (GTA) --- a negative time delay --- occurs when such conversion is regarded as an opposite kind of effect~\cite{Deng2011}. The fundamental cause of the GTA effect is that clocks operate differently in gravitational fields based on curvature. It should be noted that the difference in coordinate time is almost equal to the difference in proper time when an observer is at a smaller gravity field and investigating the time delay effect caused by a higher gravity, such as the gravitational field of the Sun. For this reason, the Shapiro effect has been experimentally confirmed without any problems up to this point.

At least in theory, measurements of GTA at great distances can confirm dark matter and a few dark energy theories, or place upper bounds on the dark matter/energy parameters, because it has been discovered that the GTA of photons is influenced by dark matter and dark energy~\cite{Nusser2016}. The Gravity Rainbow\rev{~\cite{Magueijo2004}}, in which photons with varying energies encounter varying degrees of gravity, can be distinguished from pure General Relativity via the measurement of GTA~\rev{\cite{Deng2017}}.

Higher-dimensional theories of gravity, and in particular braneworld models embedded in Anti-de Sitter (AdS) bulk spacetimes, have attracted considerable attention as extensions of General Relativity that can potentially explain a variety of astrophysical and cosmological puzzles~\cite{Maartens2010,Brax2004}. In the Randall--Sundrum type II scenario~\cite{Randall1999a,Randall1999b}, our four-dimensional universe is conceived as a brane embedded in a higher-dimensional $\mathrm{AdS}_5$ bulk, and gravitational effects of the extra dimensions can leave observable imprints on phenomena within the brane. The modified gravitational potential arising from $\mathrm{AdS}_5$ corrections introduces extra terms in the spacetime metric that scale as $l^2/r^2$, where $l$ is the curvature radius of the AdS bulk~\cite{Dadhich2000}. These corrections become most pronounced at small radii and are expected to be negligible at large distances, naturally recovering the standard Schwarzschild form. Extra-dimensional effects on black hole physics, lensing, and accretion have been actively studied in the recent literature~\cite{Whisker2005,Casadio2002,Germani2001,Bronnikov2003,Pal2023,Banerjee2022}.

Several classical tests have already been worked out in the Garriga--Tanaka (GT) geometry~\cite{Dadhich2000}. The deflection of light and the time delay were computed by Kar and Sinha~\cite{KarSinha2003}, by Keeton and Petters~\cite{Keeton2006}, and by Dahia and de Albuquerque Silva~\cite{Dahia2015}. The last of these obtained a Solar-System bound of order $l\lesssim10^4\,$km from light deflection. The shadow of Sgr~A* in the same geometry was studied by Lemos, Campos and Brito~\cite{Lemos2024}. Other braneworld black holes were confronted with the EHT shadows of M87* and Sgr~A* by Zhang \textit{et al.}~\cite{Zhang2024}, who also computed time delays between relativistic images. Laboratory torsion-balance tests constrain $l$ to tens of micrometres or below~\cite{Kapner2007,Lee2020}. Relative to these works, the present paper (i) uses the GT metric in a consistent gauge in areal coordinates, (ii) evaluates the time delay numerically for explicit configurations and validates it against the analytic first-order result, (iii) compares quantitatively with the \textit{Cassini} Doppler measurement, and (iv) collects the corrections to the photon sphere, shadow, ISCO and Einstein ring in a single framework, with their domain of validity stated explicitly.

Our paper is organized as follows. In Section~\ref{sec:metric} we introduce the $\mathrm{AdS}_5$-modified Schwarzschild metric and discuss the role of the curvature radius $l$. In Section~\ref{sec:timedelay} we derive the time delay formula using the Lagrangian formalism for null geodesics. In Section~\ref{sec:solar} we apply this formula to the solar system and display the resulting plots. Section~\ref{sec:accretion} discusses the physical properties of thin accretion disks and marginally stable circular orbits in the modified spacetime. Section~\ref{sec:einstein_ring} presents the Einstein ring analysis. Section~\ref{sec:shadow} is devoted to the black hole shadow. Section~\ref{sec:results} collects and discusses the key results across all topics, along with our conclusions.

\section{$\mathrm{AdS}_5$ Braneworld Black Hole}
\label{sec:metric}

We consider a static and spherically symmetric black hole spacetime arising in braneworld scenarios with a five-dimensional Anti-de Sitter ($\mathrm{AdS}_5$) bulk. In such models, inspired by higher-dimensional gravity and the Randall--Sundrum framework, standard four-dimensional gravity is modified by the influence of an extra spatial dimension. Although matter fields are confined to a four-dimensional brane, gravitational degrees of freedom can propagate into the higher-dimensional bulk, leading to corrections to the Schwarzschild geometry on the brane~\cite{Randall1999b}.

The linearized field of a point mass on the RS-II brane obtained by Garriga and Tanaka~\cite{Dadhich2000} is given in isotropic coordinates $(t,\rho,\theta,\phi)$:
\begin{align}
ds^2 &= -\left(1-\frac{2M}{\rho}-\frac{4Ml^2}{3\rho^3}\right)dt^2 \nonumber\\
&\quad+\left(1+\frac{2M}{\rho}+\frac{2Ml^2}{3\rho^3}\right)\left(d\rho^2+\rho^2d\Omega^2\right).
\label{GTiso}
\end{align}
Here the coefficient $2Ml^2/(3\rho^3)$ multiplies the angular part of the metric as well as the radial one. Transforming to the areal radius $r^2=\rho^2\left(1+2M/\rho+2Ml^2/3\rho^3\right)$, i.e.\ $r=\rho+M+Ml^2/(3\rho^2)+O(M^2)$, one finds $g_{rr}\simeq1+2M/r+2Ml^2/r^3$, with $g_{tt}$ unchanged at this order~\cite{Majumdar2005,Dahia2015}.
The effective four-dimensional metric describing the braneworld black hole in areal coordinates is therefore

\begin{equation}
ds^2=-A(r)\,dt^2+B(r)dr^2
+r^2(d\theta^2+\sin^2\theta\,d\phi^2)
\label{metric}
\end{equation}
where
\begin{equation}
 \begin{aligned}
  A(r) &=\left(1 - \frac{2M}{r} - \frac{4Ml^2}{3r^3}\right) \\
B(r)&=\left(1 - \frac{2M}{r} - \frac{2Ml^2}{r^3}\right)^{-1} 
\end{aligned} \label{AB}   
\end{equation}

 $M$ denotes the black hole mass, $r$ is the radial coordinate, and $l$ is the curvature radius of the $\mathrm{AdS}_5$ bulk. In the original version the coefficient $2Ml^2/(3r^3)$ of the isotropic form was copied into $g_{rr}$ while $r^2d\Omega^2$ was kept, which mixes two gauges. A coordinate-independent check is the weak-field deflection angle. The metric~(\ref{AB}) gives $\alpha=(4M/b)(1+l^2/b^2)$, in agreement with Refs.~\cite{KarSinha2003,Keeton2006}.

The terms proportional to $\frac{Ml^2}{r^3}$ arise from the influence of the extra dimension and constitute the leading correction to the Schwarzschild solution. These contributions become increasingly important in the strong-gravity regime near the event horizon, where higher-dimensional effects are expected to be most pronounced. In the limit $l\to0$, the metric smoothly reduces to the Schwarzschild spacetime of General Relativity. Conversely, nonzero values of $l$ encode deviations from classical black hole physics and provide a possible observational signature of extra dimensions~\cite{Bronnikov2003,Maartens2010,Whisker2005}.

The parameter $l$ is directly related to the curvature scale of the $\mathrm{AdS}_5$ bulk and determines the strength of the higher-dimensional corrections. It is connected to the five-dimensional cosmological constant $\Lambda_5$ through $\Lambda_5 = -\frac{6}{l^2}$.
Thus, $l$ controls the departure of the braneworld geometry from the Schwarzschild black hole. For distances far from the black hole, where $r \gg l$, the correction terms decay rapidly as $r^{-3}$, and the spacetime approaches the Schwarzschild solution. Near the horizon, however, the extra-dimensional contributions can significantly modify the causal structure, geodesic motion, gravitational lensing, black hole shadows, and signal propagation times.

\textit{Domain of validity.} The GT field is a linearized, large-distance result, valid for $r\gg M$ and $r\gg l$~\cite{Keeton2006}. The Solar-System time delay of Secs.~\ref{sec:timedelay} and \ref{sec:solar} lies inside this domain. The horizon, the ISCO and the photon sphere do not, and promoting the GT field to an exact metric there is not justified. In particular, the zeros of $A$ and $B^{-1}$ do not coincide: $A=0$ at $r_A\simeq2M+l^2/(3M)$ and $B^{-1}=0$ at $r_B\simeq2M+l^2/(2M)$. In the shell $r_A<r<r_B$ the metric signature is degenerate, and the surface $A=0$ is not a regular horizon. For this reason Zhang \textit{et al.}~\cite{Zhang2024} discard the GT metric and use near-horizon braneworld geometries instead. Strong-field RS-II black holes have been constructed numerically by Figueras and Wiseman~\cite{Figueras2011}, and generalized to rotation by Biggs and Santos~\cite{Biggs2022}. Accordingly, the results of Secs.~\ref{sec:accretion}--\ref{sec:shadow} should be read as a perturbative extrapolation valid for $l\ll M$. In that regime the quantities computed there ($r_{ph}$, $r_{sh}$, $r_{\rm ISCO}$, $E$, $L$, $\Omega$) depend only on $g_{tt}$.

Furthermore, braneworld black holes are closely connected to the AdS/CFT correspondence~\cite{Maldacena1998,Gubser1998,Witten1998}, which relates gravitational dynamics in an $\mathrm{AdS}_5$ bulk to a conformal field theory living on its boundary. Within this framework, the higher-dimensional corrections appearing in Eq.~(\ref{metric}) may be interpreted as manifestations of holographic effects arising from the dual field theory description. Consequently, the study of observables such as time delay and black hole shadows in this spacetime provides a useful probe of both extra-dimensional gravity and holographic physics.

\section{General expression for the gravitational time delay}
\label{sec:timedelay}

We consider a general static and spherically symmetric spacetime described by the line element

\begin{equation}
ds^{2}
=
-A(r)\,dt^{2}
+B(r)\,dr^{2}
+r^{2}\left(d\theta^{2}
+\sin^{2}\theta\,d\phi^{2}\right),
\label{metric_general}
\end{equation}

\begin{figure}[ht]
    \centering
    \includegraphics[width=0.9\linewidth]{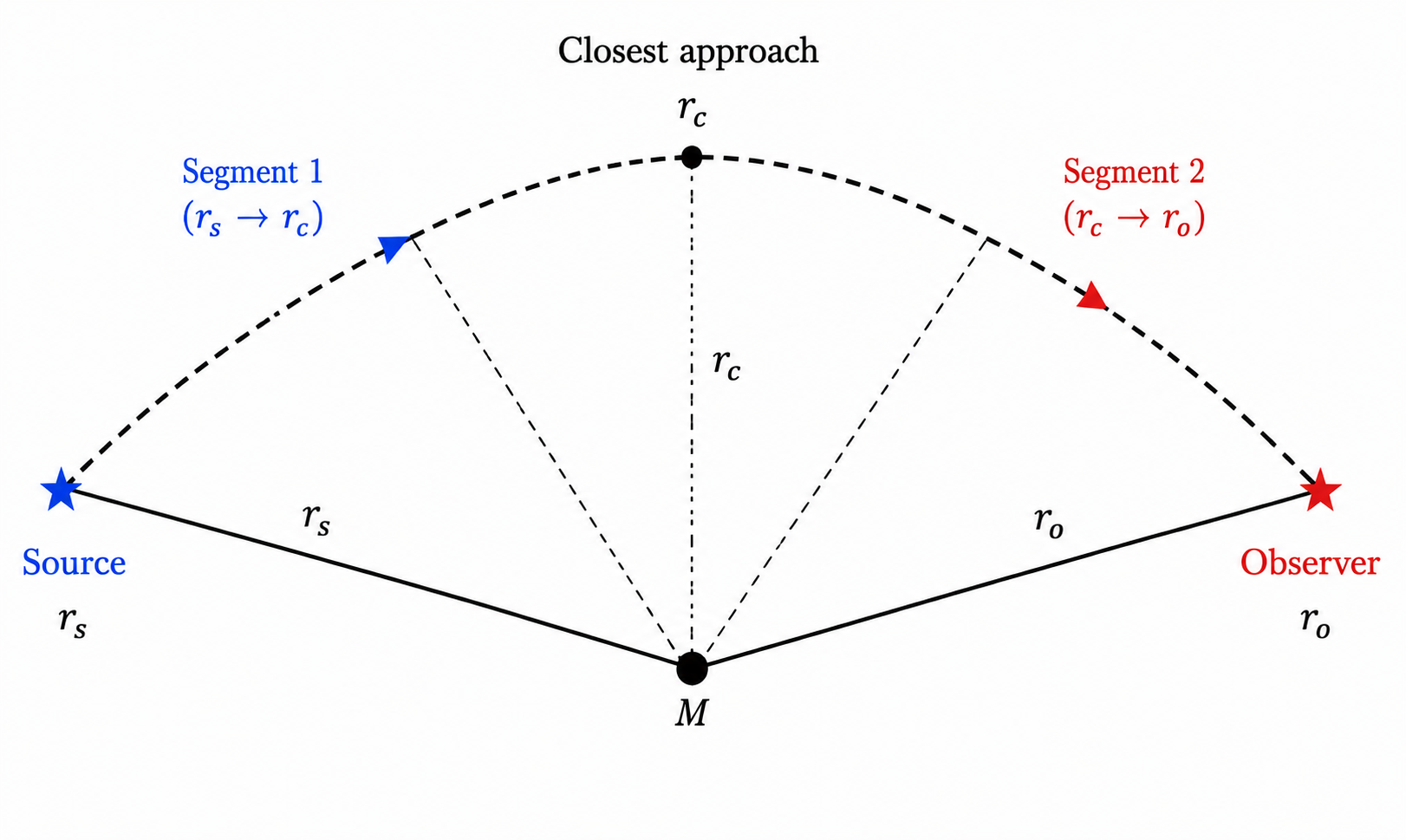}
    \caption{Schematic illustration of the gravitational time-delay geometry for light propagation in the curved spacetime of a black hole.}
    \label{fig gravity}
\end{figure}

where $A(r)$ and $B(r)$ are arbitrary positive functions of the radial coordinate. Without loss of generality, the photon trajectory is confined to the equatorial plane, $\theta=\pi/2$. The corresponding Lagrangian is

\begin{equation}
2\mathcal{L}
=
-A(r)\dot t^{2}
+B(r)\dot r^{2}
+r^{2}\dot\phi^{2},
\label{lagrangian}
\end{equation}

where the overdot denotes differentiation with respect to an affine parameter.

Since the metric is independent of $t$ and $\phi$, the corresponding conserved quantities are

\begin{equation}
E=A(r)\dot t,
\qquad
L=r^{2}\dot\phi,
\label{constants}
\end{equation}

where $E$ and $L$ denote the conserved energy and angular momentum of the photon, respectively. Defining the impact parameter

\begin{equation}
b=\frac{L}{E},
\label{impact}
\end{equation}

and imposing the null condition,

\begin{equation}
ds^{2}=0,
\end{equation}

one obtains

\begin{equation}
-A(r)\dot t^{2}
+B(r)\dot r^{2}
+r^{2}\dot\phi^{2}=0.
\end{equation}

Substituting Eq.~(\ref{constants}) into the above equation yields

\begin{equation}
\dot r^{2}
=
\frac{E^{2}}{A(r)B(r)}
\left(
1-\frac{A(r)b^{2}}{r^{2}}
\right).
\label{radialeq}
\end{equation}

Using $\dot t=E/A(r)$ together with Eq.~(\ref{radialeq}), the coordinate time satisfies\rev{~\cite{Weinberg1972}}

\begin{equation}
\frac{dt}{dr}
=
\sqrt{\frac{B(r)}{A(r)}}
\,
\frac{1}
{\sqrt{1-\dfrac{A(r)b^{2}}{r^{2}}}}.
\label{dtdr}
\end{equation}

Consequently, the total coordinate travel time for a photon emitted at the radial coordinate $r_s$, propagating to the point of closest approach $r_c$, and finally reaching an observer located at $r_o$ is

\begin{equation}
t_{\rm curved}
=
\int_{r_c}^{r_s}
\frac{\sqrt{B(r)/A(r)}}
{\sqrt{1-\dfrac{A(r)b^{2}}{r^{2}}}}
\,dr
+
\int_{r_c}^{r_o}
\frac{\sqrt{B(r)/A(r)}}
{\sqrt{1-\dfrac{A(r)b^{2}}{r^{2}}}}
\,dr.
\label{tcurved}
\end{equation}

The turning point is determined from the condition $\dot r(r_c)=0$, which gives

\begin{equation}
b^{2}
=
\frac{r_c^{2}}{A(r_c)}.
\label{rccondition}
\end{equation}

For comparison, the corresponding propagation time in flat spacetime is obtained by setting $A(r)=B(r)=1$, yielding

\begin{equation}
t_{\rm flat}
=
\int_{b}^{r_s}
\frac{dr}
{\sqrt{1-\dfrac{b^{2}}{r^{2}}}}
+
\int_{b}^{r_o}
\frac{dr}
{\sqrt{1-\dfrac{b^{2}}{r^{2}}}},
\label{tflat}
\end{equation}

The gravitational time delay is therefore defined as the excess propagation time with respect to the corresponding flat-spacetime trajectory,

\begin{equation}
\Delta t
=
t_{\rm curved}
-
t_{\rm flat}.
\label{timedelay}
\end{equation}

Substituting Eqs.~(\ref{tcurved}) and (\ref{tflat}) into Eq.~(\ref{timedelay}), we obtain the general expression

\begin{align}
\Delta t
&=\Bigg[
\int_{r_c}^{r_s}
\frac{\sqrt{B(r)/A(r)}}
{\sqrt{1-\dfrac{A(r)b^{2}}{r^{2}}}}
\,dr
+
\int_{r_c}^{r_o}
\frac{\sqrt{B(r)/A(r)}}
{\sqrt{1-\dfrac{A(r)b^{2}}{r^{2}}}}
\,dr \Bigg]
\nonumber\\
&\quad
-
\Bigg[\int_{b}^{r_s}
\frac{dr}
{\sqrt{1-\dfrac{b^{2}}{r^{2}}}}
+
\int_{b}^{r_o}
\frac{dr}
{\sqrt{1-\dfrac{b^{2}}{r^{2}}}} \Bigg].
\label{generaldelay}
\end{align}

Eq(\ref{generaldelay}) is valid for an arbitrary static, spherically symmetric spacetime and we can compute $r_c$ for particular different values of $b$ via Eq.(\ref{rccondition}). In the following section, we specialize this expression to the effective four-dimensional AdS$_5$ braneworld black hole metric by substituting the corresponding metric functions $A(r)$ and $B(r)$ is given in Eqs.\ref{AB}.

Expanding Eq.~(\ref{generaldelay}) to first order in $M$, with $B^{-1}=1-2M/r-\kappa Ml^2/r^3$ and $r_s,r_o\gg b$, the $l$-dependent part of the one-way excess delay is
\begin{equation}
\Delta t_{\rm diff}\simeq(4+\kappa)\frac{GMl^2}{c^3b^2}=\frac{6GMl^2}{c^3b^2}\quad(\kappa=2,\ \text{GT}).
\label{analytic}
\end{equation}
The inconsistent form of the original version, $\kappa=2/3$, would give $14GMl^2/(3c^3b^2)$. For a round trip, Eq.~(\ref{analytic}) gives $12GMl^2/(c^3b^2)$, which reproduces the corresponding term of Eq.~(54) of Ref.~\cite{Dahia2015} in the thin-brane limit. We evaluate Eq.~(\ref{generaldelay}) numerically with 40-digit arithmetic, removing the integrable singularity at $r_c$ analytically. The results agree with Eq.~(\ref{analytic}) to better than $10^{-4}$ (Tables~\ref{tab1} and \ref{tab2}). All values refer to $b=R_\odot$, observer at $r_o=1\,$AU and source at $r_s=7.4\,$AU, with $l$ in km. $\Delta t_{\rm diff}$ is insensitive to $r_s$ and $r_o$, since the braneworld term converges for $r_{s,o}\gg b$.


\begin{table}[ht]

\centering
\caption{One-way gravitational time delay (s) in the AdS$_5$ braneworld and Schwarzschild spacetimes for different values of $M$, with $l=10^4\,$km, $b=R_\odot$, $r_o=1\,$AU and $r_s=7.4\,$AU. The last column is Eq.~(\ref{analytic}).}
\label{tab1}

\resizebox{0.5\textwidth}{!}{%
\begin{tabular}{|c|c|c|c|c|}
\hline
$M~(M_\odot)$ &
$\Delta t_{\mathrm{AdS}_5}$ &
$\Delta t_{\mathrm{Sch}}$ &
$\Delta t_{\mathrm{diff}}=\Delta t_{\mathrm{AdS}_5}-\Delta t_{\mathrm{Sch}}$ &
$6GMl^2/(c^3b^2)$ \\
\hline
1 & $1.490498\times10^{-4}$ & $1.490437\times10^{-4}$ & $6.106\times10^{-9}$ & $6.106\times10^{-9}$ \\
\hline
2 & $2.981001\times10^{-4}$ & $2.980879\times10^{-4}$ & $1.221\times10^{-8}$ & $1.221\times10^{-8}$ \\
\hline
3 & $4.471509\times10^{-4}$ & $4.471326\times10^{-4}$ & $1.832\times10^{-8}$ & $1.832\times10^{-8}$ \\
\hline
4 & $5.962022\times10^{-4}$ & $5.961778\times10^{-4}$ & $2.443\times10^{-8}$ & $2.442\times10^{-8}$ \\
\hline
5 & $7.452540\times10^{-4}$ & $7.452234\times10^{-4}$ & $3.053\times10^{-8}$ & $3.053\times10^{-8}$ \\
\hline
\end{tabular}%
}
\end{table}

\begin{table}[ht]

\centering
\caption{One-way excess time delay (s) for different values of $l$ (km), with $M=1\,M_\odot$, $b=R_\odot$, $r_o=1\,$AU and $r_s=7.4\,$AU. The constant last column shows that $\Delta t_{\rm diff}$ follows an $l^2$ law with no offset at $l=0$.}
\label{tab2}

\resizebox{0.5\textwidth}{!}{%
\begin{tabular}{|c|c|c|c|}
\hline
$l$ (km) & $\Delta t_{\mathrm{diff}}$ (numerical) &
$6GMl^2/(c^3b^2)$ &
$\Delta t_{\mathrm{diff}}/l^2$ (s\,km$^{-2}$) \\
\hline
0     & $0$ & $0$ & -- \\
\hline
2000  & $2.443\times10^{-10}$ & $2.442\times10^{-10}$ & $6.106\times10^{-17}$ \\
\hline
4000  & $9.770\times10^{-10}$ & $9.770\times10^{-10}$ & $6.106\times10^{-17}$ \\
\hline
6000  & $2.198\times10^{-9}$ & $2.198\times10^{-9}$ & $6.106\times10^{-17}$ \\
\hline
8000  & $3.908\times10^{-9}$ & $3.908\times10^{-9}$ & $6.106\times10^{-17}$ \\
\hline
10000 & $6.106\times10^{-9}$ & $6.106\times10^{-9}$ & $6.106\times10^{-17}$ \\
\hline
\end{tabular}%
}
\end{table}

\begin{figure}[ht]
    \centering
    \includegraphics[width=1\linewidth]{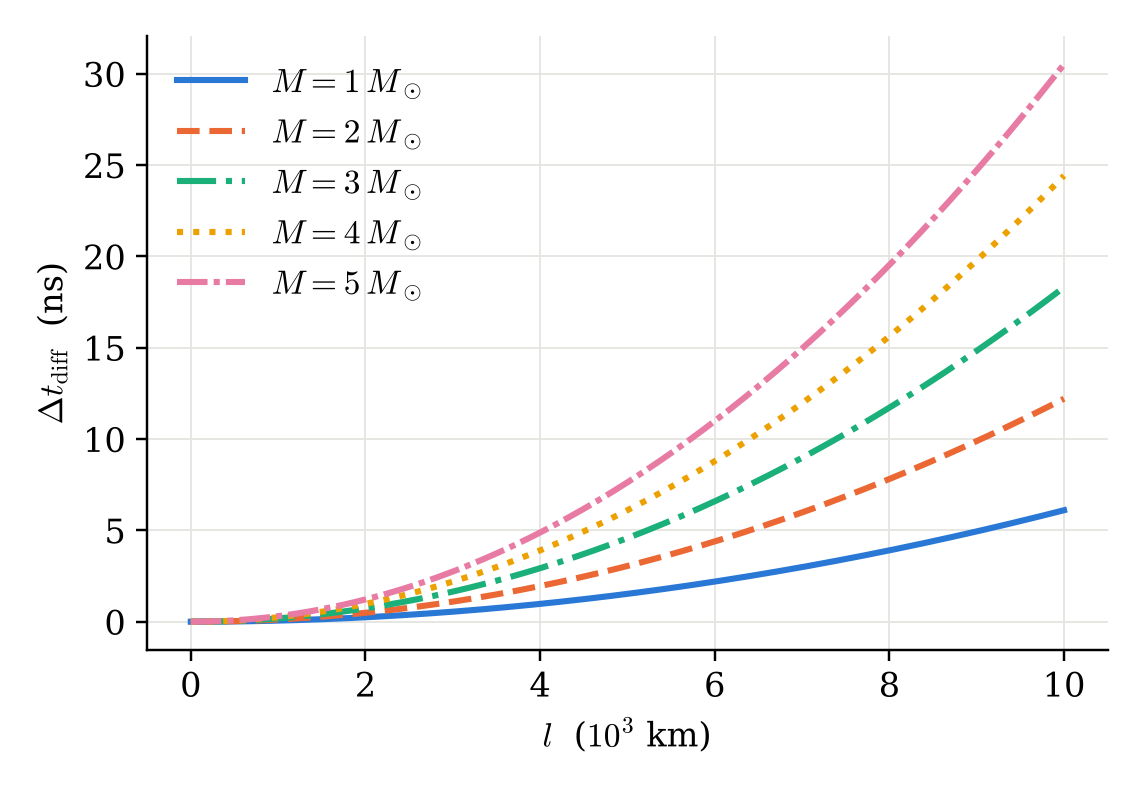}
   \caption{Time-delay difference, $\Delta t_{\mathrm{diff}}=\Delta t_{\mathrm{AdS}_5}-\Delta t_{\mathrm{Sch}}$, as a function of  curvature parameter $l$ for different black hole masses $M$ ($M_\odot$), recomputed with the metric~(\ref{AB}) for $b=R_\odot$, with $l$ in units of $10^3\,$km}.
    \label{figa}
\end{figure}

\begin{figure}[ht]
    \centering
    \includegraphics[width=1\linewidth]{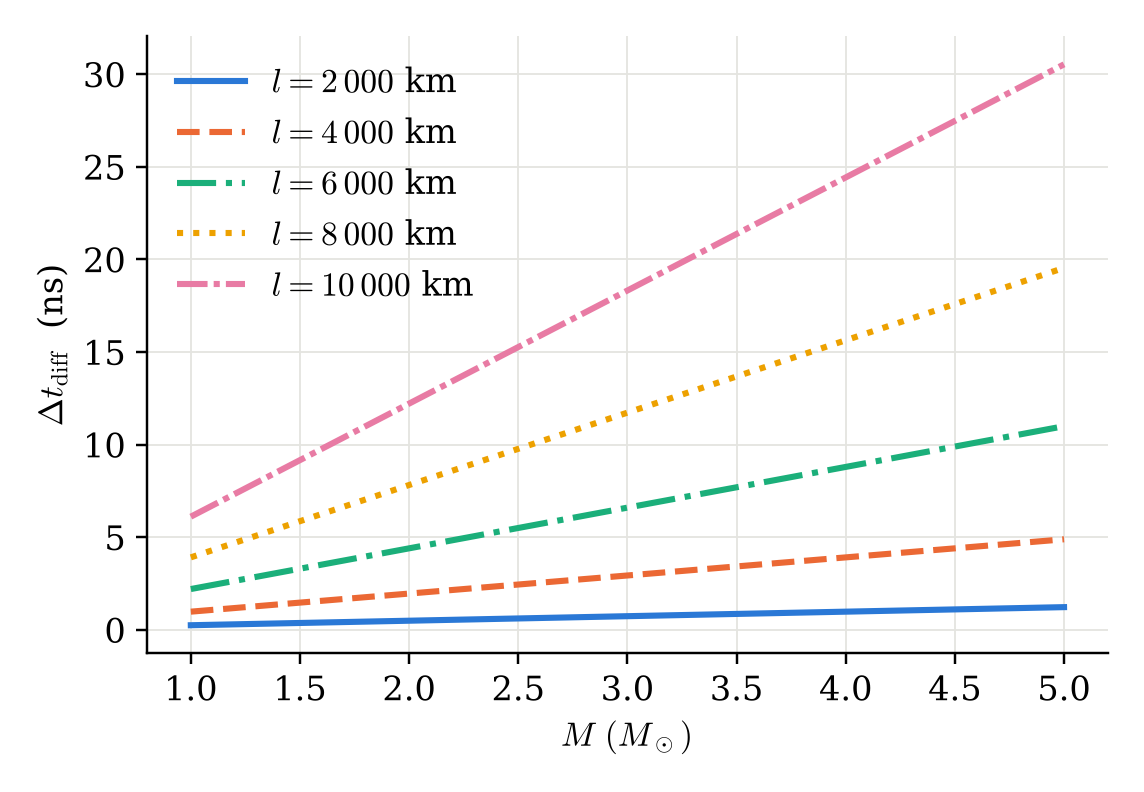}
   \caption{Time-delay difference $\Delta t_{\mathrm{diff}}$ as a function of the black hole mass $M$($M_\odot$) for different values of the curvature parameter $l$, recomputed with the metric~(\ref{AB}) for $b=R_\odot$, with $l$ in km}.
    \label{figb}
\end{figure}

\section{Solar-System Comparison}
\label{sec:solar}

To assess the observational relevance of the AdS$_5$ braneworld model, we consider a Solar-System configuration with a solar-mass lens ($M=1 M_\odot$) and a solar-grazing impact parameter ($b=1R_\odot$). The corresponding numerical values of the gravitational time delay are listed in Table~\ref{tab:solar}. As expected, the excess time delay,
\begin{equation}
\Delta t_{\rm diff}
=
\Delta t_{\rm AdS_5}
-
\Delta t_{\rm Sch},
\end{equation}
vanishes in the Schwarzschild limit ($l=0$) and increases monotonically with the AdS$_5$ braneworld parameter $l$, as $l^2$, following Eq.~(\ref{analytic}).

The \textit{Cassini} experiment~\cite{Cassini} measured the frequency shift $y=d\Delta t/dt$ of the two-way radio link at a minimum impact parameter $b\approx1.6\,R_\odot$, rather than $\Delta t$ itself. In GR, $y_{\rm GR}=-4(1+\gamma)(GM/c^3)\,\dot b/b$. The braneworld term follows from the two-way delay $12GMl^2/(c^3b^2)$:
\begin{equation}
y_l=-\frac{24GMl^2}{c^3}\frac{\dot b}{b^3},\qquad \frac{y_l}{y_{\rm GR}}=\frac{3l^2}{b^2}.
\end{equation}
It scales as $b^{-3}$ rather than logarithmically. At the minimum impact parameter it mimics an effective shift $\delta\gamma_{\rm eff}=6l^2/b^2$. \textit{Cassini} found $\gamma-1=(2.1\pm2.3)\times10^{-5}$. Requiring $\delta\gamma_{\rm eff}\lesssim6.7\times10^{-5}$ (the $2\sigma$ upper end) at $b=1.6\,R_\odot$ gives

\[
l \lesssim 3.7\times10^{3}\,\mathrm{km}\approx2.5\times10^{-5}\,\mathrm{AU},
\]
an order-of-magnitude upper bound, since a complete analysis would fit $y_l$ to the full Doppler time series. It is comparable to the light-deflection bound $l\lesssim10^4\,$km of Ref.~\cite{Dahia2015}. It is about 40 times stronger than the value $3\times10^{-3}\,$AU given in the original version, which resulted from the gauge inconsistency in $g_{rr}$ and an underestimate of $\Delta t_{\rm diff}$ (for $l=10^{-3}\,$AU, Eq.~(\ref{analytic}) gives $1.37\times10^{-6}\,$s rather than $0.65\times10^{-9}\,$s). Both astrophysical bounds are many orders of magnitude weaker than the torsion-balance bounds~\cite{Kapner2007,Lee2020}.

\begin{table}[ht]
\centering

\caption{Gravitational time delay in the Solar-System configuration for a solar-mass lens ($M=1M_\odot$) and a solar-grazing impact parameter ($b=1R_\odot$), with $r_o=1\,$AU and $r_s=7.4\,$AU. The last column is the effective PPN shift at the \textit{Cassini} impact parameter $b=1.6\,R_\odot$.}
\label{tab:solar}

\resizebox{0.5\textwidth}{!}{%
\begin{tabular}{|c|c|c|c|}
\hline
$l$ (km) &
$\Delta t_{\rm AdS_5}$ (s) &
$\Delta t_{\rm diff}$ (s) &
$\delta\gamma_{\rm eff}$ \\
\hline
0     & $1.4904370\times10^{-4}$ & $0$ & $0$ \\
\hline
1000  & $1.4904376\times10^{-4}$ & $6.11\times10^{-11}$ & $4.8\times10^{-6}$ \\
\hline
2000  & $1.4904394\times10^{-4}$ & $2.44\times10^{-10}$ & $1.9\times10^{-5}$ \\
\hline
3000  & $1.4904425\times10^{-4}$ & $5.50\times10^{-10}$ & $4.4\times10^{-5}$ \\
\hline
3700  & $1.4904454\times10^{-4}$ & $8.36\times10^{-10}$ & $6.6\times10^{-5}$ \\
\hline
5000  & $1.4904523\times10^{-4}$ & $1.53\times10^{-9}$ & $1.2\times10^{-4}$ \\
\hline
10000 & $1.4904981\times10^{-4}$ & $6.11\times10^{-9}$ & $4.8\times10^{-4}$ \\
\hline
\end{tabular}%
}
\end{table}

\section{Physical Properties of Thin Accretion Disks}
\label{sec:accretion}

Compact X-ray sources are widely interpreted as binary stellar systems consisting of an ordinary star and a compact object, such as a neutron star or a black hole~\cite{Shakura1973,Novikov1973}. In these systems, matter from the normal companion star is gradually drawn toward the compact object under the influence of gravity. As the transferred material spirals inward, it forms an accretion disk surrounding the compact source. Within the disk, viscous interactions and internal friction transport angular momentum outward, thereby allowing matter to drift inward toward the central object~\cite{Shakura1973,Page1974}. Simultaneously, these dissipative processes convert mechanical energy into heat, producing intense electromagnetic radiation, particularly in the X-ray region of the spectrum~\cite{Frank2002}.

In steady-state accretion models, the gravitational potential energy released by the infalling matter is transformed into thermal energy within the disk~\cite{Novikov1973,Page1974}. A fraction of this energy escapes in the form of radiation and can be observed through radio, optical, and X-ray telescopes. The analysis of such emitted radiation provides important information regarding both the structure of the accretion disk and the physical nature of the compact central object~\cite{Frank2002,Bambi2017}.

In the present analysis, we consider a geometrically thin accretion disk~\cite{Novikov1973}. For such a configuration, the vertical thickness of the disk is assumed to be much smaller than its radial extension, implying that the disk material remains concentrated near the equatorial plane. If $H$ denotes the half-thickness of the disk and $R$ represents a characteristic radial distance, then the thin-disk approximation requires
\begin{equation}
\frac{H}{R} \ll 1.
\end{equation}

The geometry of the disk is conveniently described using cylindrical coordinates $(r,\phi,z)$, where the extension in the vertical direction is negligible compared with the radial dimension~\cite{Shakura1973}. Viscous stresses and frictional dissipation generate thermal energy inside the disk, while radiative cooling from the disk surface removes this heat. Consequently, the disk can be regarded as being in hydrodynamic equilibrium, and the mass accretion rate $\dot{M}$ remains constant in time~\cite{Novikov1973,Page1974}.

The inner boundary of the disk is located at the marginally stable circular orbit, denoted by $r_\mathrm{ms}$~\cite{Bardeen1972}. Outside this radius, matter follows nearly circular Keplerian trajectories characterized by the angular velocity $\Omega = d\phi/dt$.

For a non-rotating compact object, the surrounding spacetime is static and spherically symmetric. The metric coefficients, together with the specific energy $E$, the specific angular momentum $L$, and the angular velocity $\Omega$, depend only on the radial coordinate $r$~\cite{Chandrasekhar1983}. The averaged surface density of the disk is defined as
\begin{equation}
\Sigma = \int_{-H}^{H} \langle\rho_0\rangle\,dz,
\end{equation}
where $\rho_0$ denotes the rest-mass density and $\langle\rho_0\rangle$ represents its average over time and azimuthal angle~\cite{Novikov1973}. The matter distribution in the disk may be modeled as an anisotropic fluid with energy-momentum tensor~\cite{Page1974}
\begin{equation}
T^{\mu\nu} = \rho_0 u^\mu u^\nu + 2u^{(\mu}q^{\nu)} + t^{\mu\nu},
\end{equation}
where $q^\mu$ is the energy-flow vector and $t^{\mu\nu}$ denotes the stress tensor measured in the averaged rest frame of the fluid. These quantities satisfy the orthogonality conditions
\begin{equation}
u_\mu q^\mu = 0, \qquad u_\mu t^{\mu\nu} = 0.
\end{equation}
The viscous torque characterizing the disk structure is
\begin{equation}
W^r_{\ \phi} = \int_{-H}^{H}\langle t^r_{\ \phi}\rangle\,dz,
\end{equation}
and the radiant energy flux emitted from the disk surface is
\begin{equation}
F(r) = \langle q^z\rangle.
\end{equation}

Conservation of rest mass gives $\dot{M} = -2\pi\sqrt{-g}\,\Sigma u^r = \mathrm{const}$, showing that the accretion rate is independent of radius~\cite{Novikov1973}. Conservation of energy and angular momentum, combined with the geodesic relation $E_{,r} = \Omega L_{,r}$, yields the radiative flux distribution~\cite{Page1974,Novikov1973}:
\begin{equation}
F(r) = -\frac{\dot{M}}{4\pi\sqrt{-g}}\,\frac{\Omega_{,r}}{(E-\Omega L)^2}
\int_{r_\mathrm{ms}}^{r}(E-\Omega L)\,L_{,r}\,dr\rev{,}
\label{flux}
\end{equation}
where $\sqrt{-g}=r\sqrt{A(r)B(r)}$ in the equatorial plane. This expression is derived under the no-torque boundary condition at the inner edge of the disk~\cite{Page1974}. The efficiency of converting accreted rest-mass energy into radiation is~\cite{Novikov1973}
\begin{equation}
\epsilon = 1 - E(r_\mathrm{ms}).
\end{equation}
Assuming local thermodynamic equilibrium, the disk emits approximately as a blackbody~\cite{Frank2002}:
\begin{equation}
F(r) = \sigma T^4(r),
\end{equation}
where $T(r)$ is the effective temperature and $\sigma$ is the Stefan--Boltzmann constant. The observed luminosity spectrum is~\cite{Bambi2017}
\begin{equation}
L(\nu) = \frac{8\pi h\cos i}{c^2}
\int_{r_\mathrm{in}}^{r_\mathrm{out}}\int_0^{2\pi}
\frac{\nu_e^3\,r\,dr\,d\phi}{\exp\!\left(\dfrac{h\nu_e}{k_B T}\right)-1},
\end{equation}
where $i$ is the disk inclination angle, $h$ is Planck's constant, $k_B$ is Boltzmann's constant, and $\nu_e$ is the emitted frequency. The emitted and observed frequencies are related by the gravitational redshift factor~\cite{Misner1973}
\begin{equation}
1+z = \frac{1+\Omega r\sin i\sin\phi}{\sqrt{g_{tt}-\Omega^2 g_{\phi\phi}}}.
\end{equation}

\subsection{Marginally Stable Circular Orbits}
\label{subsec:isco}

For a static, spherically symmetric spacetime, the metric takes the form~\cite{Chandrasekhar1983}
\begin{equation}
ds^2 = -g_{tt}(r)\,dt^2 + g_{rr}(r)\,dr^2 + g_{\theta\theta}(r)\,d\theta^2 + g_{\phi\phi}(r)\,d\phi^2.
\end{equation}
Restricting to the equatorial plane $\theta=\pi/2$, the Lagrangian for a massive particle is
\begin{equation}
\mathcal{L} = -g_{tt}\dot{t}^2 + g_{rr}\dot{r}^2 + g_{\phi\phi}\dot{\phi}^2,
\end{equation}
with conserved specific energy and angular momentum~\cite{Bardeen1972}
\begin{equation}
E = \frac{g_{tt}}{\sqrt{g_{tt}-g_{\phi\phi}\Omega^2}}, \qquad
L = \frac{g_{\phi\phi}\Omega}{\sqrt{g_{tt}-g_{\phi\phi}\Omega^2}}.
\end{equation}
The effective potential for radial motion is~\cite{Misner1973}
\begin{equation}
V_\mathrm{eff}(r) = -1 + \frac{E^2}{g_{tt}} - \frac{L^2}{g_{\phi\phi}}.
\end{equation}
Circular orbits satisfy $V_\mathrm{eff}=0$ and $dV_\mathrm{eff}/dr=0$, giving the orbital angular velocity~\cite{Bardeen1972}
\begin{equation}
\Omega^2 = \frac{g_{tt,r}}{g_{\phi\phi,r}}.
\end{equation}
The marginally stable circular orbit (ISCO) is determined by $d^2V_\mathrm{eff}/dr^2=0$~\cite{Bardeen1972}. For the Schwarzschild geometry with $g_{tt}=1-2M/r$ and $g_{\phi\phi}=r^2$, one recovers the familiar results $\Omega^2=M/r^3$,
\begin{equation}
E = \frac{1-\frac{2M}{r}}{\sqrt{1-\frac{3M}{r}}}, \qquad
L = \frac{\sqrt{Mr}}{\sqrt{1-\frac{3M}{r}}},
\end{equation}
and the ISCO radius $r_\mathrm{ISCO}=6M$~\cite{Bardeen1972,Novikov1973}.

\begin{figure*}[t]
\centering
\includegraphics[width=\textwidth]{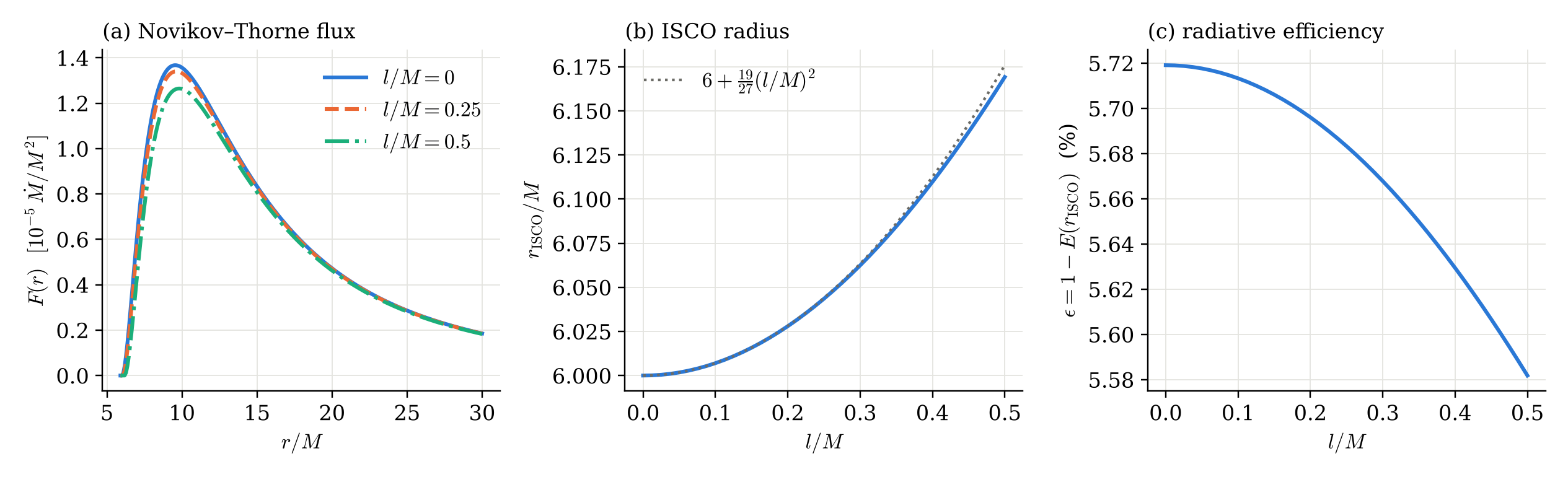}
\caption{(a) Radiative flux $F(r)$ of the thin disk for $l/M=0,\,0.25,\,0.5$. (b) ISCO radius and (c) efficiency $\epsilon=1-E(r_{\rm ISCO})$ as functions of $l/M$, computed with the metric~(\ref{AB}).}
\label{fig:diskflux}
\end{figure*}

\begin{figure*}[t]
\centering
\includegraphics[width=\textwidth]{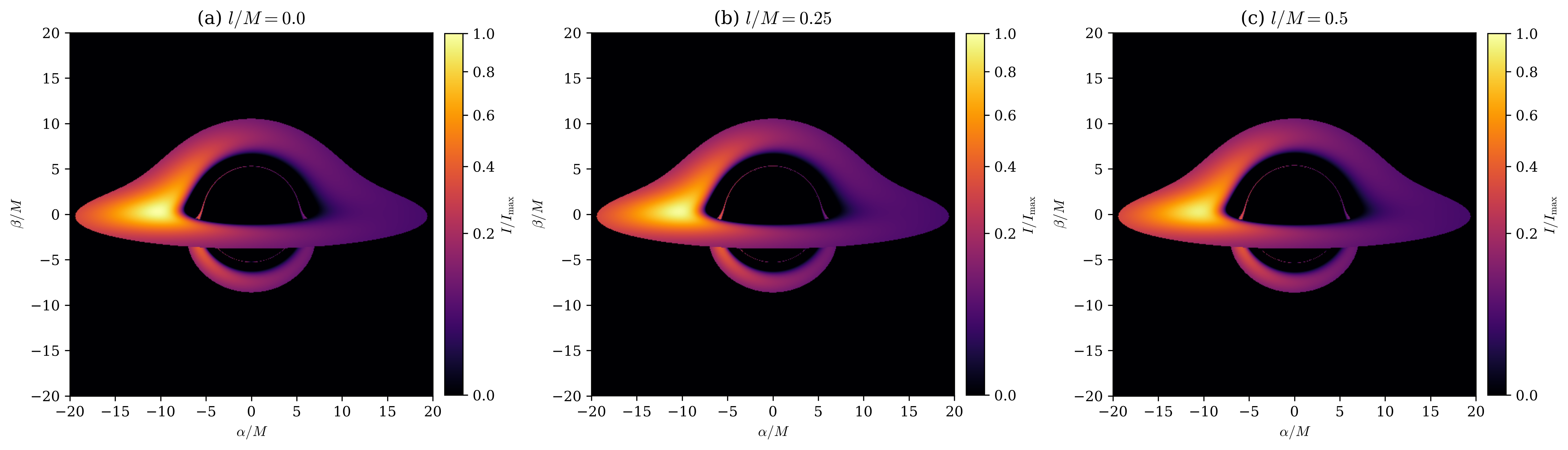}
\caption{Ray-traced images of the geometrically thin, optically thick Novikov--Thorne} accretion disk around the $\mathrm{AdS}_5$-modified black hole for $M=1$ and (a) $l/M=0$ (Schwarzschild limit), (b) $l/M=0.25$ and (c) $l/M=0.5$, with $l$ in units of $M$. The images are computed with the metric~(\ref{metric}) for an inclination of $80^\circ$. The disk extends from $r_{\rm ISCO}$ ($6.000M$, $6.044M$ and $6.169M$, respectively) to $20M$. The intensity $I=g^4F(r)$ includes gravitational and Doppler redshift, and all panels are normalized to the same maximum.
\label{fig:accretion_combined}
\end{figure*}

For the metric~(\ref{AB}), $g_{tt}=A$ and $g_{\phi\phi}=r^2$, so that $\Omega^2=A'/(2r)$, and $E$, $L$ and $r_{\rm ISCO}$ depend only on $A$. Solving $d^2V_{\rm eff}/dr^2=0$ and evaluating Eq.~(\ref{flux}), we find to leading order
\begin{equation}
r_{\rm ISCO}\simeq6M+\frac{19}{27}\frac{l^2}{M},\qquad
\epsilon\simeq0.0572-5.8\times10^{-3}\left(\frac{l}{M}\right)^2.
\end{equation}
For example, $r_{\rm ISCO}=6.028M$ and $6.169M$, and $\epsilon=5.70\%$ and $5.58\%$, for $l/M=0.2$ and $0.5$, compared with $6M$ and $5.72\%$ for Schwarzschild. The peak of $F(r)$ moves from $9.55M$ to $9.8M$ and decreases by about $7.5\%$ at $l/M=0.5$ (Fig.~\ref{fig:diskflux}). Here $l$ is expressed in units of $M$. Ray-traced images of the disk, obtained by integrating the null geodesics of the metric~(\ref{AB}) back from a distant observer, are shown in Fig.~\ref{fig:accretion_combined}. The differences from the Schwarzschild image are small, consistent with an $(l/M)^2$ correction.

\section{Einstein Ring in the Modified Spherically Symmetric Spacetime}
\label{sec:einstein_ring}

We study photon trajectories confined to the equatorial plane ($\theta=\pi/2$) in the spacetime~(\ref{metric})~\cite{Virbhadra2000}. The conserved quantities are $E=A(r)\dot{t}$ and $L=r^2\dot{\phi}$, and the null condition $ds^2=0$ yields
\begin{equation}
\dot{r}^2 = \frac{1}{B(r)}\!\left(\frac{E^2}{A(r)}-\frac{L^2}{r^2}\right).
\end{equation}
Defining the impact parameter $b=L/E$~\cite{Bozza2002}, the trajectory equation becomes
\begin{equation}
\left(\frac{dr}{d\phi}\right)^2 = \frac{r^4}{B(r)}\!\left(\frac{1}{b^2 A(r)}-\frac{1}{r^2}\right).
\end{equation}
At the distance of closest approach $r=r_0$, the radial velocity vanishes, giving~\cite{Darwin1959}
\begin{equation}
b(r_0) = \frac{r_0}{\sqrt{A(r_0)}}.
\label{eq:impact}
\end{equation}

The total deflection angle of light is~\cite{Bozza2002,Virbhadra2000}
\begin{equation}
\alpha(r_0) = 2\int_{r_0}^{\infty}\frac{dr}{r}
\sqrt{\frac{1}{1-\frac{2M}{r}-\frac{2Ml^2}{r^3}}}\,
\frac{1}{\sqrt{\dfrac{A(r_0)}{A(r)}\dfrac{r^2}{r_0^2}-1}}
-\pi.
\label{eq:deflection}
\end{equation}

In the thin-lens approximation, the lens equation reads~\cite{Schneider1992}
\begin{equation}
\beta = \theta - \frac{D_{LS}}{D_S}\,\alpha(r_0),
\end{equation}
where $D_L$, $D_S$, and $D_{LS}$ are the observer--lens, observer--source, and lens--source distances, respectively. For perfect alignment ($\beta=0$), the Einstein ring angle $\theta_E$ satisfies~\cite{Einstein1936,Schneider1992}
\begin{equation}
\theta_E = \frac{D_{LS}}{D_S}\,\alpha(r_0).
\label{eq:einstein_cond}
\end{equation}
The impact parameter is related to the angular position by $b=D_L\theta_E$. Equating with Eq.~(\ref{eq:impact}), we obtain
\begin{equation}
D_L\theta_E = \frac{r_0}{\sqrt{1-\dfrac{2M}{r_0}-\dfrac{4Ml^2}{3r_0^3}}}.
\label{eq:constraint}
\end{equation}
The Einstein ring angle $\theta_E$ is determined by solving the coupled system of Eqs.~(\ref{eq:deflection}), (\ref{eq:einstein_cond}), and (\ref{eq:constraint}). The Einstein ring radius in the lens plane is~\cite{Schneider1992,Virbhadra2000}
\begin{equation}
R_E = D_L\theta_E = \frac{r_0}{\sqrt{1-\dfrac{2M}{r_0}-\dfrac{4Ml^2}{3r_0^3}}}
\label{eq:einstein_radius}
\end{equation}
For galaxy-scale lensing systems, the parameter $l$ is constrained to be much smaller than the impact scale~\cite{Bronnikov2003,Pal2023}. For $b\gg M,\,l$, Eq.~(\ref{eq:deflection}) gives $\alpha\simeq(4M/b)(1+l^2/b^2)$. Solving Eqs.~(\ref{eq:einstein_cond}) and (\ref{eq:constraint}) then gives $\theta_E\simeq\theta_{E,0}\,[1+l^2/(2R_{E,0}^2)]$, where $\theta_{E,0}=\sqrt{4MD_{LS}/(D_LD_S)}$ and $R_{E,0}=D_L\theta_{E,0}$. For $l=3.7\times10^3\,$km, a solar-mass lens at $D_L=4\,$kpc with $D_S=8\,$kpc ($R_{E,0}\approx4\,$AU, $\theta_{E,0}\approx1\,$mas) gives $\delta\theta_E/\theta_E\approx2\times10^{-11}$. A galaxy-scale lens of $10^{12}M_\odot$ at $D_L=1\,$Gpc with $D_S=2\,$Gpc gives $\sim10^{-28}$. Neither is observable.

The photon sphere is obtained from the condition $d(r^2/A(r))/dr=0$, or equivalently $2A(r)-rA'(r)=0$~\cite{Claudel2001}, which for the present metric gives
\begin{equation}
2 - \frac{6M}{r} - \frac{20Ml^2}{3r^3} = 0.
\end{equation}
In the limit $l\to 0$, this reduces to $r=3M$, recovering the standard Schwarzschild photon sphere~\cite{Misner1973}.

\section{Shadow Cast by the $\mathrm{AdS}_5$ Black Hole}
\label{sec:shadow}

In this section, we analyze the optical appearance of the $\mathrm{AdS}_5$-modified black hole through the study of its shadow~\cite{Luminet1979,Falcke2000}. A crucial ingredient is the existence of the unstable photon sphere~\cite{Claudel2001}. We employ the Hamilton--Jacobi approach\rev{~\cite{Jacobi1866}} to study the propagation of light rays around the black hole described by the metric~(\ref{metric}). The dynamics of massless particles are governed by the Hamilton--Jacobi equation~\cite{Misner1973,Chandrasekhar1983}
\begin{equation}
\frac{\partial\mathcal{J}}{\partial\sigma}
= -\frac{1}{2}\,g^{\alpha\beta}\frac{\partial\mathcal{J}}{\partial x^\alpha}\frac{\partial\mathcal{J}}{\partial x^\beta},
\end{equation}
where $\mathcal{J}$ denotes the Jacobi action and $\sigma$ is an affine parameter along the photon trajectory.

The separability of the Hamilton--Jacobi equation allows the action to be written as~\cite{Carter1968}
\begin{equation}
\mathcal{J} = -Et + L\phi + \mathcal{J}_r(r) + \mathcal{J}_\theta(\theta),
\end{equation}
with conserved photon energy $E$ and angular momentum $L$. The function governing the radial motion is
\begin{equation}
\mathcal{R}(r) = \frac{1}{B(r)}\!\left(\frac{E^2}{A(r)}-\frac{L^2}{r^2}\right), \qquad \dot{r}^2 = \mathcal{R}(r).
\end{equation}

The boundary of the shadow is determined by photons moving along unstable spherical orbits at constant radial coordinate $r=r_{ph}$, satisfying $\dot{r}=0$ and $\ddot{r}=0$, or equivalently~\cite{Hioki2009,Kumar2020}
\begin{equation}
\mathcal{R}(r_{ph}) = 0, \qquad \mathcal{R}'(r_{ph}) = 0.
\label{eq:RC}
\end{equation}
The first condition yields
\begin{equation}
\frac{r_{ph}^2}{A(r_{ph})} = \frac{3r_{ph}^5}{3r_{ph}^3-6Mr_{ph}^2-4Ml^2}.
\end{equation}

\begin{figure*}[t]
    \centering
    \includegraphics[width=\textwidth]{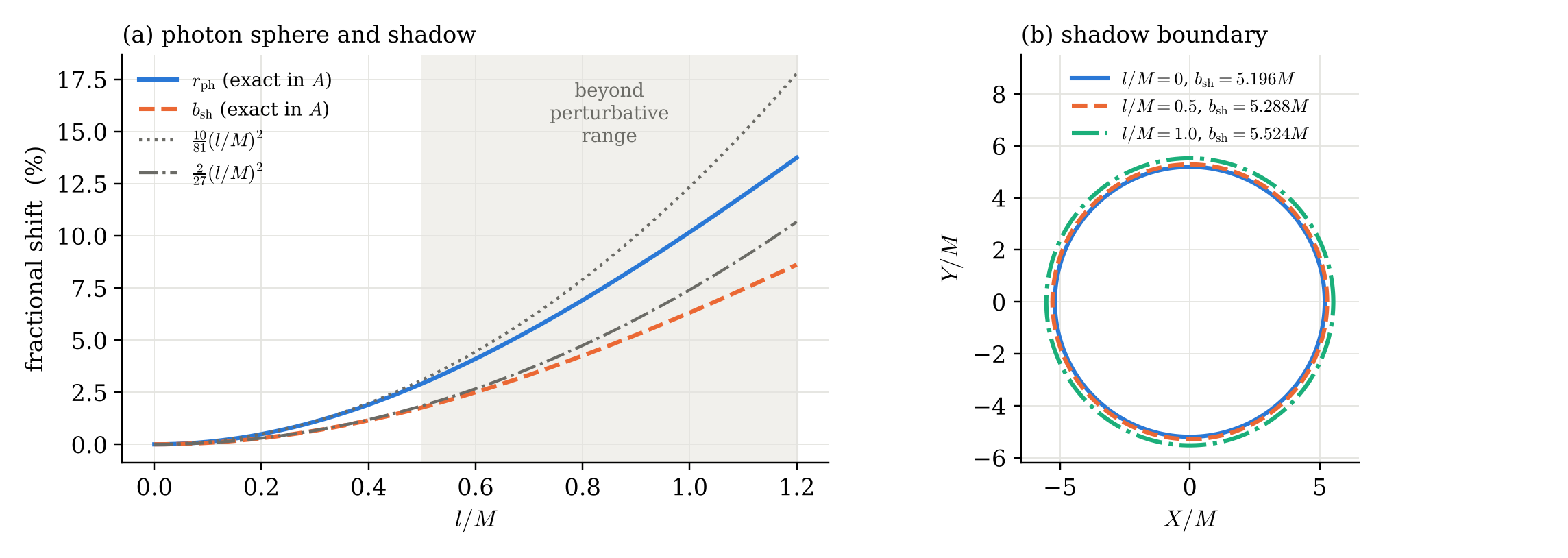}
    \caption{(a) Fractional increase of $r_{ph}$ and $r_{sh}$ relative to Schwarzschild as functions of $l/M$, with the perturbative results shown as gray lines. (b) Shadow boundary for $l/M=0,\,0.5,\,1$.}
    \label{fig:shadowradius}
\end{figure*}

\begin{figure*}[t]
    \centering
    \includegraphics[width=0.75\textwidth]{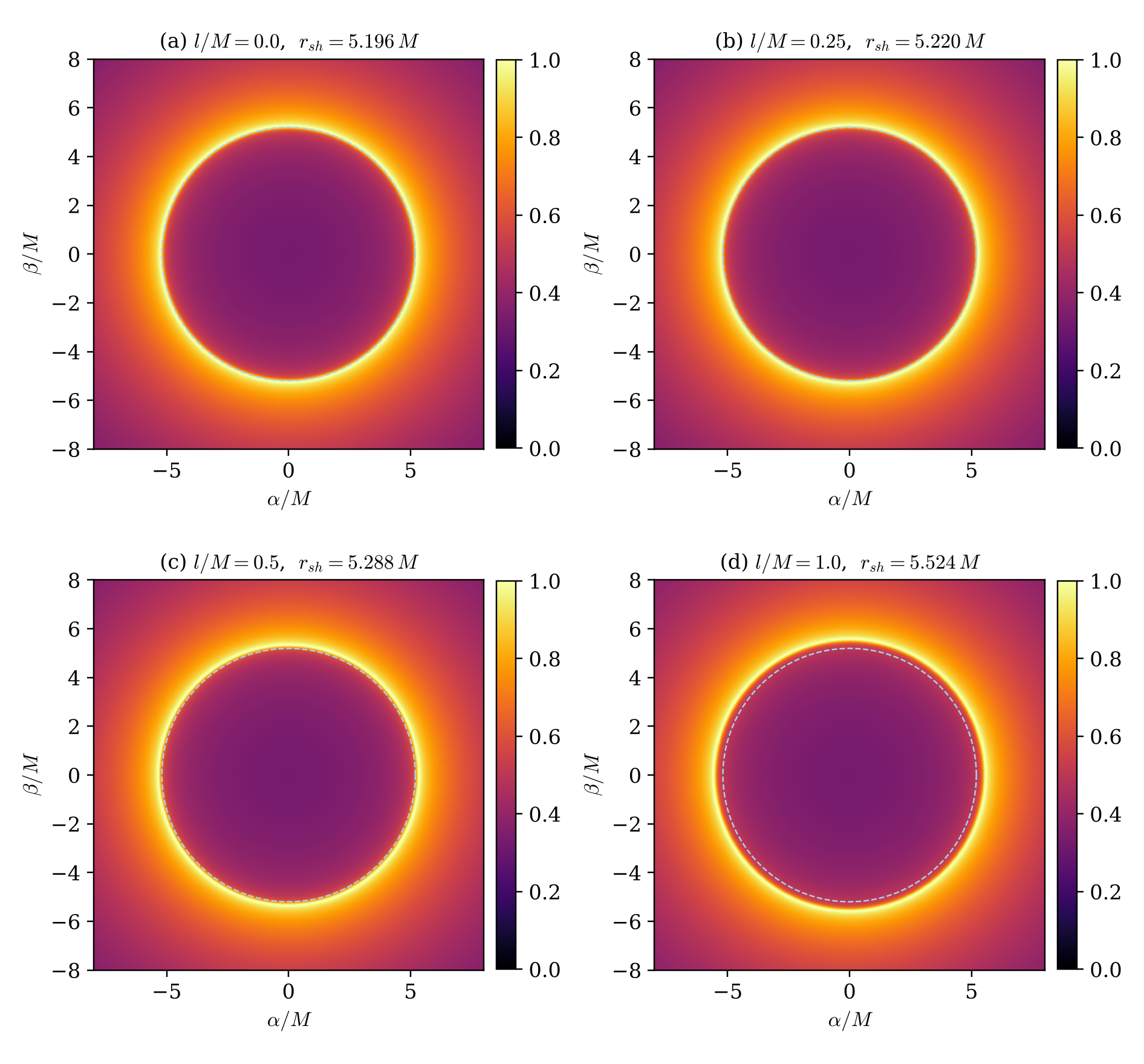}
    \caption{Shadow images of the $\mathrm{AdS}_5$-modified black hole for $M=1$ and $l/M=0,\,0.25,\,0.5,\,1$, computed with the metric~(\ref{AB}) for optically thin spherical emission. The dashed circle is the Schwarzschild shadow $r_{sh}=3\sqrt3\,M$.} As $l$ increases the shadow enlarges relative to the Schwarzschild case ($l=0$).
    \label{fig:shadow}
\end{figure*}

For an observer situated far from the black hole on the equatorial plane ($\theta_0=\pi/2$)~\cite{Vazquez2004}, the shadow radius is
\begin{equation}
r_{sh} = \sqrt{X^2+Y^2} = \sqrt{\frac{3r_{ph}^5}{3r_{ph}^3-6Mr_{ph}^2-4Ml^2}}.
\end{equation}
To leading order, $r_{ph}\simeq3M+10l^2/(27M)$ and $r_{sh}\simeq3\sqrt3M[1+(2/27)(l/M)^2]$. The combined shadow image of the $\mathrm{AdS}_5$-modified black hole is shown in Fig.~\ref{fig:shadow}; the dependence of $r_{ph}$ and $r_{sh}$ on $l$ at fixed mass is shown in Fig.~\ref{fig:shadowradius}. The EHT observations of M87* and Sgr A*~\cite{EventHorizonTelescope2019,EventHorizonTelescope2022} provide observational benchmarks that can in principle be used to constrain the curvature radius $l$~\cite{Kumar2020,Allahyari2020}. An agreement with Schwarzschild at the $\sim10\%$ level only implies $l\lesssim M$, i.e.\ $l\lesssim0.04\,$AU for Sgr~A*, consistent with Ref.~\cite{Lemos2024}. With the Solar-System bound, the predicted shadow deviation for Sgr~A* is $\lesssim3\times10^{-8}$.

\section{Results and Discussion}
\label{sec:results}
In recent years, higher-dimensional gravity theories have received considerable attention as viable extensions of general relativity. Consequently, extensive theoretical and observational efforts have been devoted to searching for signatures of extra dimensions, making their detection one of the central challenges in modern gravitational physics.
We summarize the principal findings of our investigation into the $\mathrm{AdS}_5$-braneworld Black Hole across four observables.

\textbf{Time delay}

We have investigated the gravitational time delay of light in the AdS$_5$ braneworld black hole spacetime and performed a detailed comparison with the corresponding Schwarzschild solution. Using the null geodesic formalism, we derived the coordinate time-delay expression for the braneworld geometry and carried out a comprehensive numerical analysis to quantify the influence of the AdS$_5$ curvature parameter. The numerical results presented in Tables~\ref{tab1} and \ref{tab2}, together with Figs.~\ref{figa} and \ref{figb}, demonstrate that the extra-dimensional correction systematically increases the gravitational time delay relative to the Schwarzschild case. In particular, the excess time delay follows $\Delta t_{\rm diff}\simeq6GMl^2/(c^3b^2)$, quadratic in $l$ and linear in the black hole mass, in agreement with the analytic first-order result. These results establish gravitational time delay as a sensitive probe of higher-dimensional modifications to the spacetime geometry.

To investigate the observational relevance of the model, we further considered a Solar-System configuration with a solar-mass lens and a solar-grazing impact parameter. The corresponding numerical results are summarized in Table~\ref{tab:solar}. By comparing the predicted frequency shift with the \textit{Cassini} Doppler measurement, we find that the braneworld correction remains compatible with current observational sensitivity for sufficiently small values of the AdS$_5$ parameter. Within the assumptions adopted in the present analysis, the comparison suggests an indicative upper bound
\[
l \lesssim 3.7\times10^{3}\,\mathrm{km}\approx2.5\times10^{-5}\,\mathrm{AU},
\]
beyond which the predicted excess time delay becomes comparable to or exceeds the present observational sensitivity.

The present study demonstrates that gravitational time delay provides a complementary observable to the photon sphere, black hole shadow, and accretion disk for testing higher-dimensional modifications of general relativity. Unlike local observables, the time delay probes the cumulative influence of the spacetime geometry along the photon trajectory, thereby providing an independent signature of extra-dimensional effects. Future investigations may extend the present analysis to rotating braneworld black holes, strong gravitational lensing, and gravitational-wave propagation, while future high-precision timing experiments and observations of compact astrophysical objects may provide more stringent constraints on the braneworld parameter and offer further insight into the possible existence of extra spatial dimensions.

\textbf{Thin Accretion Disk:}

The extra-dimensional term shifts the ISCO outward from its Schwarzschild value $r_\mathrm{ISCO}=6M$, reducing the accretion efficiency $\epsilon=1-E(r_\mathrm{ms})$ and displacing the peak emitted flux to larger radii and lower temperatures. To leading order $r_{\rm ISCO}\simeq6M+(19/27)l^2/M$ and $\delta\epsilon\simeq-5.8\times10^{-3}(l/M)^2$ (Fig.~\ref{fig:diskflux}). In the ray-traced images (Fig.~\ref{fig:accretion_combined}) the inner edge of the disk moves slightly outward and the peak intensity decreases by about $8\%$ at $l/M=0.5$. These are perturbative results for $l\ll M$; quantitative predictions near the horizon require the strong-field RS-II solutions~\cite{Figueras2011,Biggs2022}.

\textbf{Einstein Ring:}

The Einstein ring radius $R_E$ (Eq.~\ref{eq:einstein_radius}) is enhanced relative to the Schwarzschild prediction because the $\mathrm{AdS}_5$ correction in $g_{tt}$ deepens the effective gravitational potential, increasing the bending angle. The enhancement scales as $l^2/(2R_E^2)$ and is most pronounced at small impact parameters. For $l$ at the Solar-System bound it is $\sim10^{-11}$ for Galactic microlensing and $\sim10^{-28}$ for galaxy-scale lenses, beyond observational reach~\cite{Schneider1992,Virbhadra2000,Bozza2002}.

\textbf{Black Hole Shadow:}

Both the photon sphere radius $r_{ph}$ and the shadow radius $r_{sh}$ increase with $l$. In the limit $l\to 0$ one recovers the Schwarzschild values $r_{ph}=3M$ and $r_{sh}=3\sqrt{3}\,M$. To leading order $r_{ph}\simeq3M+10l^2/(27M)$ and $r_{sh}\simeq3\sqrt3M[1+(2/27)(l/M)^2]$. Current EHT constraints on M87* and Sgr A*~\cite{EventHorizonTelescope2019,EventHorizonTelescope2022} bound the shadow deviation at the $\sim10\%$ level, placing an upper limit on $l$ at the scale of the gravitational radius, consistent with Ref.~\cite{Lemos2024} and much weaker than the Solar-System bound; future EHT campaigns will tighten this bound~\cite{Kumar2020,Allahyari2020}.

The parameter $l$ governs all deviations uniformly, so a joint analysis of time-delay measurements, accretion  spectroscopy, lensing, and shadow imaging could place stringent complementary constraints on the extra dimension. This multi-observable approach will be especially powerful with next-generation gravitational-wave detectors, space-based interferometers, and high-resolution radio arrays.

\section*{Acknowledgments}
\label{sec:ack}

For offering research facilities, FR and MKH would like to thank the administrators of the Inter-University Centre for Astronomy and Astrophysics, Pune, India. FR is thankful to ANRF, DST, Govt.\ of India and RUSA 2.0 for financial support.

\bibliographystyle{unsrtnat}
\bibliography{refer}

\end{document}